\documentclass[%
 reprint,
superscriptaddress,
preprintnumbers,
nofootinbib,
 amsmath,amssymb,
 aps,
 prl,
floatfix,
]{revtex4-2}

\usepackage{amsmath}
\usepackage{bm}
\usepackage{booktabs}
\usepackage{xcolor}
\usepackage[colorlinks=true,linkcolor=black,citecolor=blue,urlcolor=blue]{hyperref}

\newcommand{\as}{a_s}
\newcommand{\eps}{\epsilon}
\newcommand{\cD}{\mathcal{D}}
\newcommand{\cN}{\mathcal{N}}

\newcommand{\dd}{\mathrm d}

\begin{document}

\preprint{MIT-CTP 6193}

\title{Anomalous dimension of the BFKL detector in QCD at two loops and beyond}

\author{Hao Chen}
\email{hao\_chen@mit.edu}
\affiliation{Center for Theoretical Physics, Massachusetts Institute of Technology, Cambridge, Massachusetts 02139, USA}

\author{Wan-Li Ju}
\email{wju@ualberta.ca}
\affiliation{Department of Physics, Hebei University, Baoding, 071002, China}
\affiliation{Hebei Key Laboratory of High-precision Computation and Application of Quantum Field Theory, Baoding, 071002, China}
\affiliation{Hebei Research Center of the Basic Discipline for Computational Physics, Baoding, 071002, China}
\affiliation{Department of Physics, University of Alberta, Edmonton AB T6G 2J1, Canada}
\author{Tong-Zhi Yang}
\email{tongzhi.yang@m.scnu.edu.cn}
\affiliation{State Key Laboratory of Nuclear Physics and Technology, Institute of Quantum Matter,
South China Normal University, Guangzhou 510006, China}
\affiliation{South China Center for Particle and Nuclear Physics, South
China Normal University, Guangzhou 510006, China}
\affiliation{Guangdong Basic Research Center of Excellence for Structure and Fundamental Interactions of Matter,
Guangdong Provincial Key Laboratory of Nuclear Science, Guangzhou 510006, China}
\author{Zhen-Hua Zhang}
\email{zhhzhang@pku.edu.cn}
\affiliation{School of Physics, Peking University, Beijing 100871, China}
\affiliation{Center for High Energy Physics, Peking University, Beijing 100871, China}
\author{Hua Xing Zhu}
\email{zhuhx@pku.edu.cn}
\affiliation{School of Physics, Peking University, Beijing 100871, China}
\affiliation{Center for High Energy Physics, Peking University, Beijing 100871, China}

\begin{abstract}
The BFKL detector probes high-energy QCD evolution through
final-state color correlations. This work presents its complete two-loop
anomalous dimension and the three-loop corrections in the large-$n_f$
approximation.
For generic Lorentz spin $J_L$, our results demonstrate a critical-dimension relation between the
anomalous dimension of the BFKL detector ($\Gamma_{D}$) and the
BFKL eigenvalue ($\omega_G$), more specifically, 
\[
\Gamma_{D} (J_L)\, =\,
 -\omega_G\!\left(\eps_*-J_L/2, \eps_*\right),
\]
where $\eps_*$ is the critical value at which
the running of the strong coupling vanishes in
$d=4-2\eps_*$ dimensions.
The required higher-order terms in the dimensional regulator on BFKL eigenvalue are extracted from the rapidity renormalization group
equation in the soft sector of forward scattering, within the
framework of soft-collinear effective theory with Glauber interactions.
 This agreement suggests interpreting final-state color
correlations and small-$x$ evolution as projections of the same Regge
trajectory onto different conformal reference frames.
\end{abstract}

\maketitle
Small-$x$ dynamics in deep-inelastic scattering (DIS) connects nonperturbative hadron structure with the high-energy behavior of QCD.
In this regime, the convergence of fixed-order calculations deteriorates as higher perturbative orders are enhanced by powers of $\as\ln(1/x)\sim1$, which has prompted decades-long investigations of the factorization and resummation of these asymptotic contributions~\cite{Salam:1998tj,Ciafaloni:1999yw,SabioVera:2005tiv,Bonvini:2016wki,Ball:2017otu}.

In the dilute domain, where the photon virtuality $Q^2$  far exceeds  the saturation  scale squared  $Q_s^2(x)$, namely $Q^2\gg Q_s^2(x)$, leading-logarithmic (LL) resummation was established through the work of Balitsky, Fadin, Kuraev, and Lipatov (BFKL)~\cite{Fadin:1975cb,Kuraev:1977fs,Balitsky:1978ic}. The corresponding  equation resums LL corrections by iterating real-emission and virtual kernels over strongly ordered rapidity intervals, and was subsequently extended to next-to-leading-logarithmic (NLL) accuracy in QCD~\cite{Fadin:1998py,Ciafaloni:1998gs}. Progress toward next-to-next-to-leading-logarithmic (NNLL) accuracy in QCD includes the three-loop gluon trajectory~\cite{DelDuca:2021vjq,Falcioni:2021buo,Caola:2021izf,Falcioni:2021dgr},  {the separation of Regge-pole and Regge-cut contributions~\cite{Caron-Huot:2017fxr,Falcioni:2021dgr},} the two-loop single-gluon Lipatov emission vertex~\cite{Abreu:2024xoh,Buccioni:2024gzo}, and the Born-level  {central emission of three partons}~\cite{DelDuca:1999iql,Antonov:2004hh,Byrne:2025phh}, complemented by related calculations~\cite{Byrne:2022wzk,Gromov:2015vua,Velizhanin:2015xsa} in $\mathcal{N}=4$ super-Yang--Mills theory.

In parallel, soft-collinear effective theory (SCET)~\cite{Bauer:2000ew,Bauer:2000yr,Bauer:2001ct,Bauer:2001yt,Beneke:2002ph} has been extended to include Glauber interactions~\cite{Rothstein:2016bsq}. In this formulation, the collinear and soft contributions exhibit a factorized structure after the decoupling field redefinition~\cite{Bauer:2001yt}. Renormalization of ultraviolet and rapidity divergences in each sector gives rise to renormalization group equations (RGEs) and rapidity renormalization group equations ~\cite{Chiu:2011qc,Chiu:2012ir}, respectively, whose solutions evolve the relevant scales and resum large logarithms at small $x$. In particular, this framework has been applied to higher-loop Regge trajectories~\cite{Moult:2022lfy}, small-$x$ DIS factorization~\cite{Neill:2023jcd}, and multi-Glauber factorization and color-channel evolution~\cite{Gao:2024qsg,Gao:2024fyz,Rothstein:2024fpx}.

Beyond the dilute regime, when $Q^2$ approaches $Q_s^2(x)$, multiple interactions between the projectile partons and the target field become non-negligible. To address this, the Balitsky--Kovchegov (BK) equation~\cite{Mueller:1993rr,Balitsky:1995ub,Kovchegov:1999yj} extends linear BFKL evolution by incorporating nonlinear terms in the leading-color, mean-field approximation, while its finite-color extension is the Balitsky--Jalilian-Marian--Iancu--McLerran--Weigert--Leonidov--Kovner (Balitsky--JIMWLK) evolution  equation~\cite{Jalilian-Marian:1997jhx,Weigert:2000gi,Iancu:2000hn,Ferreiro:2001qy}, formulated within the Color Glass Condensate (CGC) effective theory~\cite{McLerran:1993ni,Gelis:2010nm}. Both LL equations have been extended to NLL accuracy via the NLO BK kernel and the finite-color NLO Balitsky--JIMWLK Hamiltonian~\cite{Balitsky:2007feb,Balitsky:2013fea,Kovner:2013ona}, as well as in $\mathcal{N}=4$ super-Yang--Mills theory~\cite{Balitsky:2009xg}.  Further advances toward NNLL accuracy have been made in Refs.~\cite{Caron-Huot:2016tzz,Brunello:2025rhh}. 
 
In recent years, connections between spacelike  small-$x$ dynamics and timelike soft radiation in collider observables have been actively uncovered.  More explicitly, this analogy holds  between the BK/Balitsky--JIMWLK equations  and the Banfi--Marchesini--Smye (BMS) equation~\cite{Banfi:2002hw} along with its extensions~\cite{Weigert:2003mm,Hatta:2013iba}, which govern the resummation of non-global  logarithms (NGLs) arising  in observables that constrain soft radiation in only part of phase space~\cite{Dasgupta:2001sh}. This correspondence is made explicit through a stereographic projection mapping angular evolution on the sphere to dipole evolution in the transverse plane~\cite{Hatta:2008st,Avsar:2009yb}, and can also be bridged by conformal transformations~\cite{Caron-Huot:2015bja} at the critical dimension.
These analyses point to a way to access small-$x$ dynamics from the timelike soft radiation. This approach can effectively circumvent the complexities induced by rapidity divergences~\cite{Chiu:2011qc,Chiu:2012ir} and zero-bin subtractions~\cite{Manohar:2006nz,Rothstein:2016bsq,Ferrera:2023vsw}, and  also benefits from modern multi-loop techniques,  such as the integration-by-parts (IBP) method~\cite{Tkachov:1981wb,Chetyrkin:1981qh,Laporta:2000dsw} and differential equations~\cite{Kotikov:1990kg,Remiddi:1997ny,Gehrmann:1999as,Henn:2013pwa}.

A systematic framework for studying timelike radiation is provided by light-ray operators, which naturally arises from understanding detectors in conformal field theory~\cite{Hofman:2008ar,Kravchuk:2018htv,Kologlu:2019mfz,Caron-Huot:2022eqs}.  
In this work,  we  emphasize the  BFKL detector in particular and its connection to the BFKL equation. The BFKL detector was introduced in Ref.~\cite{Chang:2025zib} by projecting a product of two  color-charge detectors onto a state of definite Lorentz spin $J_L$, enabling an operator-level description of color correlations in high-energy QCD evolution. At the one-loop level, the renormalization of the BFKL detector and the coupled BFKL--DGLAP mixing near trajectory intersections were analyzed in Ref.~\cite{Chang:2025zib}, demonstrating that for generic $J_L$, the leading-order (LO) anomalous dimension of the BFKL detector can reproduce the LL BFKL eigenvalue.
Beyond leading order, however, running-coupling effects must be accounted for when relating timelike and spacelike evolution in QCD~\cite{Caron-Huot:2015bja}. A potentially useful setting for doing so is the critical point in $d=4-2\eps_*$ dimensions, where the $d$-dimensional beta function vanishes and conformal symmetry is restored~\cite{Braun:2013tva,Braun:2016qlg,Braun:2018mxm}, see Refs.~\cite{Braun:2017cih,Braun:2019wyx,Braun:2020zjm,Braun:2020yib,Chen:2026lsc} for some recent applications. In the present paper,  we test the relation between the detector anomalous dimension and the BFKL eigenvalue at this critical point through two loops and for the large-$n_f$ contribution at three loops.

\section{Anomalous dimension of the BFKL detector}

\paragraph{Definition and notation} For an arbitrary Lorentz spin $J_L$, the BFKL detector is proposed as~\cite{Chang:2025zib}
\begin{multline}\label{eq:DBFKL}
 \cD_{J_L}(z)=\frac{\Gamma(d-2+J_L)}{\Gamma\big(\tfrac{d-2+J_L}{2}\big)^2}
 \int D^{d-2}z_1\,D^{d-2}z_2 \\
 \times\left(\frac{2z_1\cdot z_2}{(2z_1\cdot z)(2z_2\cdot z)}\right)^{-J_L/2}
 :\!\cN^c(z_1)\cN^c(z_2)\!:\,,
\end{multline}
where $z_1$ and $z_2$ denote future-directed null directions, and $D^{d-2}z$ represents the invariant celestial measure, which reduces to the standard solid-angle measure on the $z^0=1$ section. 
The color-number detector $\cN^a(z)$ inserts the color charge operator $T_i^a$~\cite{Catani:1996vz} for each parton $i$ moving in the $z$ direction. Normal ordering excludes same-parton contributions ($i=j$).

We consider its insertion in the unpolarized process $\gamma^*(q)\to X$, where $q$ is the virtual photon momentum with $q^2>0$. 
To facilitate the calculation, we align the spatial axis with $z$ in the photon rest frame when evaluating the phase-space integrals over final-state emissions. This factors out all $z$-dependence, enabling us to express $\langle\cD_{J_L}(z)\rangle$ as a convolution of the detector kernel and the color-color correlation function, more specifically, 
\begin{multline}\label{eq:zetaint}
 \langle\cD_{J_L}(z)\rangle=
 \frac{\Gamma(2-2\eps)}{\Gamma(1-\eps)^2}
 \frac{(q^2)^\gamma}{(2q\cdot z)^{2\gamma}}\\
 \times\int_0^1\dd\zeta\,\zeta^\gamma\,
 {}_2F_1(\gamma,\gamma;1-\eps;1-\zeta)\,
 \mathcal F(\zeta,\eps),
\end{multline}
where $\gamma = -J_L/2$ parameterizes the Lorentz spin, and $\eps = (4-d)/2$ is the dimensional regulator. 
The color-color correlator is defined as
\begin{multline}\label{eq:F-definition}
 \mathcal F(\zeta,\eps) = \sum_X \int d\Phi_X
 \sum_{i\ne j}\delta(\zeta-\zeta_{ij}) \langle\mathcal M_X|T_i{\cdot} T_j|\mathcal M_X\rangle,
 \nonumber
\end{multline}
where $\zeta_{ij} = q^2(p_i{\cdot} p_j)/(2 p_i {\cdot} q \, p_j {\cdot} q) = (1-\cos\theta_{ij})/2$ measures the angular separation between the final-state partons $i$ and $j$, and $|\mathcal{M}_X\rangle$ denotes the amplitude for $\gamma^*(q) \to X$.

\paragraph{Color-color correlation} $\mathcal F(\zeta)$ bears a kinematic resemblance to the energy-energy correlator (EEC)~\cite{Basham:1978bw}, with differences residing solely in the color algebra and the energy weight assigned to the detected partons. To this end, this work approaches $\mathcal F(\zeta)$ using the methods developed in~\cite{Dixon:2018qgp,Luo:2019nig,Gao:2020vyx}. 
To start with, \texttt{FeynArts}~\cite{Hahn:2000kx} and \texttt{FeynCalc}~\cite{Mertig:1990an,Shtabovenko:2016sxi} are utilized to generate the amplitudes and insert the color charge operators for the detected partons through $\mathcal{O}(\alpha_s^2)$ and the large-$n_f$ contribution of $\mathcal{O}(\alpha_s^3)$. 
Here, the pure virtual corrections are extracted from the quark form factor~\cite{Kramer:1986sg,Matsuura:1988sm,Gehrmann:2005pd,Baikov:2009bg,Gehrmann:2010ue}. 
The new real contributions consist of the real-virtual and double-real terms at $\mathcal{O}(\alpha_s^2)$, as well as the real-real-virtual terms at $\mathcal{O}(\alpha_s^3 n_f^2)$, together with their corresponding coupling counterterms.

The IBP method~\cite{Tkachov:1981wb,Chetyrkin:1981qh,Laporta:2000dsw} is exploited to reduce the phase-space and loop integrals to master integrals (MIs). 
In this approach, reverse unitarity~\cite{Anastasiou:2002yz} is applied to implement the on-shell condition for the real emissions and to handle the angular measurement on $\zeta_{ij}$ via
\begin{equation}
\delta(\mathcal{M}_{ij}(\zeta)) = \frac{1}{2\pi i}
\left(
\frac{1}{\mathcal{M}_{ij}(\zeta)-i\varepsilon}
-
\frac{1}{\mathcal{M}_{ij}(\zeta)+i\varepsilon}
\right),
\label{eq:4}
\end{equation}
where $\mathcal{M}_{ij}(\zeta) = 2\,\zeta\,p_i{\cdot}q\,p_j{\cdot}q\,-q^2\,p_i{\cdot}p_j$. 
To fully reduce the phase-space integrals involving these non-linear propagators, additional identities are supplied to \texttt{LiteRed}~\cite{Lee:2012cn,Lee:2013mka} for IBP identity generation:
\begin{equation}
\bigl[2\,\zeta\,p_i{\cdot}q\,p_j{\cdot}q\,-q^2\,p_i{\cdot}p_j \bigr]
\bigl[\delta(\mathcal{M}_{ij}(\zeta))\bigr]^k =
\bigl[\delta(\mathcal{M}_{ij}(\zeta))\bigr]^{k-1},\nonumber
\end{equation}
which are subsequently fed into \texttt{FIRE5}~\cite{Smirnov:2014hma} and an in-house program for the IBP reduction.

Up to $\mathcal{O}(\alpha_s^2)$, the resulting MIs are mapped onto those computed in NLO EEC~\cite{Dixon:2018qgp,Luo:2019nig,Gao:2020vyx}.  
To evaluate the MIs for $\mathcal{O}(\alpha_s^3 n_f^2)$, we differentiate them with respect to $\zeta$ and use IBP reduction to express their derivatives in the same master-integral basis~\cite{Kotikov:1990kg,Remiddi:1997ny,Gehrmann:1999as}.
We then use \texttt{Canonica}~\cite{Meyer:2017joq} to transform the resulting system to the canonical form~\cite{Henn:2013pwa}, which can be solved iteratively in $\eps$.

The resulting symbol alphabet, which characterizes the arguments of the polylogarithms, includes $\{\xi, 1\pm\xi, \zeta, 1-\zeta\}$, where $\xi = \sqrt{\zeta}$. 
The boundary constants are fixed as in~\cite{Dixon:2018qgp,Luo:2019nig}: 
\textrm{(I)} the asymptotic behavior of each MI in the collinear limit $\zeta \to 0$ is in line with phase-space power-counting rules; 
\textrm{(II)} prior to converting to the canonical basis, MIs that are pure functions of uniform transcendental weight should vanish in the $\zeta \to -\infty$ limit; and 
\textrm{(III)} after taking selected weighted integrals over $\zeta$, the MIs can be mapped onto the master integrals for four-particle cuts of massless four-loop propagators~\cite{Magerya:2019cvz}.

Finally, we perform the integral in Eq.~\eqref{eq:zetaint}.
We separate the back-to-back and collinear asymptotic contributions,
$\mathcal F_{\rm b2b}$ and $\mathcal F_{\rm col}$, retaining their
exact $\eps$-dependent powers, from the regular remainder,
$\mathcal F_{\rm reg}$:
\begin{equation}
\mathcal F(\zeta)
= \mathcal F_{\rm b2b}(\zeta)
+ \mathcal F_{\rm col}(\zeta)
+ \mathcal F_{\rm reg}(\zeta)\,.
\end{equation}
The collinear sectors are immediate to integrate with the series
representation of the Gauss hypergeometric function.
For the back-to-back and regular contributions,  its Euler
integral representation is applied to recast Eq.~\eqref{eq:zetaint} into a two-fold integral. 
Re-parametrizing the integration variables as appropriate, we complete the auxiliary integrations using \texttt{PolyLogTools}~\cite{Duhr:2019tlz}.
The remaining harmonic-polylogarithm (HPL)~\cite{Remiddi:1999ew} and cyclotomic harmonic-polylogarithm (CHPL)~\cite{Ablinger:2011te} contributions are expressed as Mellin moments, yielding harmonic sums~\cite{Vermaseren:1998uu,Blumlein:1998if} and cyclotomic harmonic sums~\cite{Ablinger:2011te}, respectively, evaluated using \texttt{MT}~\cite{Hoschele:2013pvt} and \texttt{HarmonicSums}~\cite{Ablinger:2009ovq,Ablinger:2013cf,Ablinger:2014rba}.

Combining all contributions and converting the harmonic sums into known functions,
 we arrive at $\langle\cD_{J_L}(z)\rangle$ to full $\mathcal{O}(\alpha_s^2)$ accuracy through $\epsilon^0$ and at the large-$n_f$ approximation of $\mathcal{O}(\alpha_s^3)$ through $\epsilon^{-1}$.

\paragraph{Renormalization} For a generic Lorentz spin $J_L$ away from intersecting position, we renormalize
the BFKL detector multiplicatively, 
\begin{equation}\label{eq:ren}
 \langle\mathcal{D}^{B}_{J_L}(z)\rangle = Z_{J_L} \langle\mathcal{D}^R_{J_L}(z)\rangle,
\end{equation}
where $\langle\mathcal{D}^{B}_{J_L}(z)\rangle$ refers to the UV-renormalized matrix elements, and $\langle\mathcal{D}^{R}_{J_L}(z)\rangle$ denotes the finite remainder after stripping off infrared-collinear (IRC) divergences via counter term $Z_{J_L}$. 
The perturbative expansion of the resulting anomalous dimension is defined as
\begin{equation}\label{eq:Z-DE}
\Gamma_D = -\frac{1}{Z_{J_L}} \frac{\mathrm{d} Z_{J_L}}{\mathrm{d}\ln\mu} = \sum_{m=0}^{\infty} \left(\frac{\alpha_s}{4\pi}\right)^{m+1}\Gamma_D^{(m)},
\end{equation}
where $\mu$ is the renormalization scale and
\begin{align} 
 \Gamma_D^{(0)} &= -4C_A\chi^{(0)}(\gamma), \label{eq:ren:D0}
 \\
 \Gamma_D^{(1)} &= -4C_A^2 \left[\kappa(\gamma)-\frac{\beta_0}{C_A}\chi^{(1)}(\gamma)\right],  \label{eq:ren:D1}
\\
\label{eq:ren:D2}
 \Gamma_D^{(2)} &= -\frac{64}{9}C_AT_F^2n_f^2 \left[\chi^{(2)}-\tfrac{5}{3}\chi^{(1)}-\tfrac{1}{3}\chi^{(0)}\right] 
 \nonumber\\
 &\quad -\frac{32T_F^2n_f^2}{3C_A} \mathcal R(\gamma)\mathcal L(\gamma) + \mathcal{O}(n_f).  
\end{align}
Here, to study the relation between the coefficients in the $\epsilon$-expansion, we introduce
\begin{align}\label{eq:chiexp}
 \chi_{1-\eps}(\gamma) 
 &= \psi(1)+\psi(1-\eps)-\psi(\gamma)-\psi(1-\eps-\gamma) \nonumber\\
 &= \chi^{(0)}(\gamma)+\eps\chi^{(1)}(\gamma)+\eps^2\chi^{(2)}(\gamma)+\mathcal{O}(\eps^3),
\end{align}
where $\psi(x)$ is the digamma function, $\chi^{(0)}(\gamma)=2\psi(1)-\psi(\gamma)-\psi(1-\gamma)$, $\chi^{(1)}(\gamma)=\psi'(1-\gamma)-\zeta_2$, and $\chi^{(2)}(\gamma)=-\zeta_3-\psi''(1-\gamma)/2$. 
The remaining functions are given by
\begin{align}
 \phi(\gamma) &= \int_0^1\frac{\mathrm{d}x}{1+x} (x^{\gamma-1}+x^{-\gamma})[\zeta_2-\mathrm{Li}_2(x)],  \\
 \mathcal R(\gamma) &= \frac{\pi^2\cos(\pi\gamma)}{(1-2\gamma)\sin^2(\pi\gamma)} \frac{2+3\gamma(1-\gamma)}{(3-2\gamma)(1+2\gamma)},  \\
 \mathcal L(\gamma) &= \frac{10}{3}+2\psi(1-\gamma)-2\psi(2-2\gamma)-\psi(\gamma)+\psi(1) \nonumber\\
 &\quad +\frac{2+2\gamma-5\gamma^2+2\gamma^3}{(3-2\gamma)(2+3\gamma-3\gamma^2)}, \label{eq:L} \\
 \kappa(\gamma) &= \left(\frac{67}{9}-\frac{\pi^2}{3}-\frac{20T_Fn_f}{9C_A}\right)\chi^{(0)}(\gamma) -{\chi^{(0)}}{''}(\gamma)+6\zeta_3 \nonumber\\
 &\quad -\frac{3\pi^2\cos(\pi\gamma)}{(1-2\gamma)\sin^2(\pi\gamma)} -\left(1+\frac{2T_Fn_f}{C_A^3}\right)\mathcal R(\gamma) \nonumber\\
 &\quad +\frac{\pi^3}{\sin(\pi\gamma)}-4\phi(\gamma). \label{eq:kappa}
\end{align}

 \section{Eigenvalues of the BFKL equation}

In the following, we will demonstrate the critical-dimension relation between Eqs.~(\ref{eq:Z-DE}-\ref{eq:ren:D2}) and the eigenvalue of BFKL equation. 
The BFKL equation governs the rapidity evolution of the forward BFKL Green's function \(f(Y; \vec{q}_\perp, \vec{p}_\perp)\), where \(\vec{q}_\perp\) and \(\vec{p}_\perp\) are the transverse momenta at the two ends of the exchanged gluon system~\cite{Fadin:1975cb,Kuraev:1977fs,Balitsky:1978ic,Fadin:1998py,Ciafaloni:1998gs}, more explicitly
\begin{equation}\label{eq:BFKL}
\frac{\partial f (Y; \vec q_\perp,\vec p_\perp)}{\partial Y} 
 =\int\dd^{d-2}\vec k_\perp\,\mathcal K(\vec q_\perp,\vec k_\perp)
                        f(Y; \vec k_\perp,\vec p_\perp). \nonumber
\end{equation}
{\setlength{\abovedisplayskip}{4pt plus 1pt minus 1pt}%
\setlength{\belowdisplayskip}{4pt plus 1pt minus 1pt}%
\setlength{\abovedisplayshortskip}{2pt plus 1pt minus 1pt}%
\setlength{\belowdisplayshortskip}{2pt plus 1pt minus 1pt}%
The dimension-dependent  eigenvalue of the kernel $\mathcal K$ is
\begin{align}
 \omega_G(\lambda,\eps)&=
 \int\dd^{d-2}\vec p_\perp\,\mathcal K(\vec q_\perp,\vec p_\perp)
       \left(\frac{\vec p_\perp^2}{\vec q_\perp^2}\right)^{\lambda-1}\,,\nonumber
\end{align}
and its perturbative coefficients are defined by
\begin{align}\label{eq:omega-exp}
 \omega_G(\lambda,\eps)
 &=\sum_{m=0}^{\infty}\left(\frac{\alpha_s}{4\pi}\right)^{m+1}
                         \omega_G^{(m)}(\lambda,\eps).
\end{align}
Here, $\lambda$ refers to the Mellin exponent of the transverse-momentum power at zero transverse angular spin.

The LO and NLO results for $\omega_G$ are known through $\eps^0$ in Refs.~\cite{Fadin:1975cb,Kuraev:1977fs,Balitsky:1978ic,Fadin:1998py,Ciafaloni:1998gs}, and $\omega_G^{(0)}$ through $\eps^2$ was obtained in Ref.~\cite{Ciafaloni:2005cg} (see also Refs.~\cite{Camici:1996st,Camici:1997ta,Camici:1997ij,Fadin:1997hr,Fadin:1998jv} for the NLO $n_f$ contributions). Our SCET calculation reproduces $\omega_G^{(0)}$ through $\eps^2$ and yields the $n_f$ dependence in $\omega_G^{(1)}$ through $\eps$ and the $n_f^2$ contribution to $\omega_G^{(2)}$ at $\eps=0$.
We extract these terms from the soft sector of forward scattering in
SCET~\cite{Rothstein:2016bsq}, specifically:
\begin{align}\label{eq:SG-main}
 S_G^B&\propto\sum_X\int\dd\Phi_X\,
 \langle0|O_G^{AB\dagger}|X_s\rangle
 \langle X_s|O_G^{AB}|0\rangle .
\end{align}
Here $X$ enumerates the soft final states, and $A,B$ are adjoint
color indices. The Glauber operator reads
\begin{align}
 O_G^{AB} 
 =\,& \frac{i}{2}\int\dd x^-\dd y^+\,
 T\!\left\{O_{s,n}^{i,A}( \tfrac12x^- )
O_{s,\bar{n}}^{j,B}( \tfrac12y^+ )\right\}+O_s^{AB} \nonumber
\end{align}
In this expression,  $O_s^{AB}$ governs Glauber interactions between the $n$-collinear
and $\bar n$-collinear partons. The sources $O_{s,n(\bar n)}^{i(j),A(B)}$
govern soft--collinear scattering mediated by Glauber gluons.
The indices run over $\{i,j\}=\{q,\bar{q},g\}$.  
Multi-insertions of Glauber operators are irrelevant in this work, as they either produce no rapidity divergence or are prohibited in the large-$n_f$ approximation.

The calculation of $S_G^B$ entails the zero-bin subtraction between the soft and Glauber interactions~\cite{Manohar:2006nz,Rothstein:2016bsq}. In practice, we apply Glauber scaling to the virtual loop momenta while retaining the leading power terms, and then subtract them from the soft function prior to phase-space or loop integration. 
To regularise rapidity divergences, the $\eta$-regulator~\cite{Chiu:2011qc,Chiu:2012ir,Rothstein:2016bsq} is applied to double-virtual radiation, with the prescription~\cite{Lubbert:2016rku} employed for real-virtual, double-real, and real-real-virtual corrections.
The resulting soft function is  {expanded in the rapidity regulators} and subsequently in \(\epsilon\to 0\).
After $\alpha_s$ renormalization, the rapidity divergence from the bare soft function $S_G^B$ is left out by the counter term $Z_G$,
\begin{equation}\label{eq:rapidity-main}
 S_G^B(\vec q_\perp,\vec p_\perp)
 =\int\dd^{d-2}\vec k_\perp\,
 Z_G(\vec q_\perp,\vec k_\perp)
 S_G^R(\vec k_\perp,\vec p_\perp).
\end{equation}
Here $S_G^R$ is the rapidity-renormalized soft function. The anomalous dimension induced by rapidity renormalization is 
\begin{equation}
 \gamma_G(\vec q_\perp,\vec p_\perp)
 =-\int\dd^{d-2}\vec k_\perp\,
 Z_G^{-1}(\vec q_\perp,\vec k_\perp)
 \frac{\dd Z_G}{\dd\ln\nu}(\vec k_\perp,\vec p_\perp),
 \nonumber
\end{equation} 
where $\nu$ refers to the scale introduced by rapidity divergence renormalization. 
The resulting BFKL eigenvalue reads 
\begin{align}
 \omega_G(\lambda,\eps)&=\frac12\int\dd^{d-2}\vec p_\perp\,
 N_q(\vec q_\perp^{2})^{-1}
 \gamma_G(\vec q_\perp,\vec p_\perp)\nonumber\\
 &\quad\times N_q(\vec p_\perp^{2})
 \Bigl(\frac{\vec p_\perp^{2}}{\vec q_\perp^{2}}\Bigr)^{\lambda-1}.
\end{align}
Following~\cite{Fadin:1992zt,Fadin:1993qb,Fadin:1994fj,Fadin:1995km,Fadin:1996tb,Fadin:1998jv}, where the particle--particle--Reggeon (PPR) vertices are separated from the Reggeon--Reggeon--particle (RRP) vertices, we assign finite quark-bubble corrections to the external source factors by introducing the finite quark-source normalization $N_q(s)$. We have checked that the resulting BFKL kernel from SCET reproduces the LO result through $\epsilon^2$~\cite{Ciafaloni:2005cg}, the NLO kernel~\cite{Fadin:1998py,Ciafaloni:1998gs} (including the quark-loop running-coupling contribution~\cite{Balitsky:2006wa}), and the leading-color fermion-bubble running-coupling kernel~\cite{Kovchegov:2006vj,Kovchegov:2006wf} through the $\alpha_s^3 n_f^2$ term displayed below. Setting the renormalization scale $\mu^2=\vec q_\perp^{\,2}$, we obtain
\begin{widetext}
\vspace{-14pt}
\setlength{\jot}{0pt}
\begin{align}
&\omega_G^{(0)}(\lambda,\eps)\,=\,
4C_A\chi^{(0)}(\lambda)+\frac{2\eps C_A}{3}\Big[\pi^2\big(3\csc^2(\pi\lambda)-1\big) -3\big(\chi^{(0)}(\lambda)\big)^2-6\chi^{(0)}{}'(\lambda)\Big]+\frac{2\eps^2 C_A}{3}\Big[4\chi^{(0)}{}''(\lambda)
\nonumber
\\
&\qquad
+6\chi^{(0)}(\lambda)\chi^{(0)}{}'(\lambda)+\big(\chi^{(0)}(\lambda)\big)^3-16\zeta_3+\pi^2\chi^{(0)}(\lambda)\Big(\tfrac{1}{2}-3\csc^2(\pi\lambda)\Big)+6\pi^3\cot(\pi\lambda)\csc^2(\pi\lambda)\Big]
 +\mathcal{O}(\eps^3) \,,\label{eq:omega-LO}
\\
&\omega_G^{(1)}(\lambda,\eps)\,=\,
4C_A^2\Big\{\kappa(\lambda)- \frac{\beta_0}{2C_A}\Big[\big(\chi^{(0)}(\lambda)\big)^2+\chi^{(0)}{}'(\lambda)\Big]\Big\}+\frac{8\eps C_AT_Fn_f}{3}\Big[
 5\chi^{(0)}{}'(\lambda)
 -4\chi^{(0)}(\lambda)\chi^{(0)}{}'(\lambda)
 -\frac32\chi^{(0)}{}''(\lambda)+18\zeta_3\nonumber\\ 
&\qquad
-\big(\chi^{(0)}(\lambda)\big)^3+\frac{10}{3}\big(\chi^{(0)}(\lambda)\big)^2 
-\Big(\frac{56}{9}+\frac{\pi^2}{6}\Big)\chi^{(0)}(\lambda)+\pi^2\csc^2(\pi\lambda)\Big(\chi^{(0)}(\lambda)-\frac53\Big)
-\pi^3\cot(\pi\lambda)\csc^2(\pi\lambda)+\frac{5\pi^2}{9}\Big]
\nonumber
\\
&\qquad  -\frac{8\eps T_Fn_f}{C_A} \Big\{\mathcal R(\lambda)\Big[\frac{3+12\lambda+5\lambda^2-10\lambda^3}{2+7\lambda+3\lambda^2-6\lambda^3}+
 \psi\Big(\lambda+\frac12\Big)-\psi\Big(\frac32\Big) +\pi\cot(\pi\lambda)\Big]-\mathcal R{}'(\lambda)\Big\}
 +\mathcal{O}(\eps^2n_f,\eps n_f^0) \label{eq:omega-NLO}
 \,,
\\
&\omega_G^{(2)}(\lambda,0)
 \,=\,
 \frac{64C_AT_F^2n_f^2}{27}
 \Big\{\big(\chi^{(0)}(\lambda)\big)^3+3\chi^{(0)}(\lambda)\chi^{(0)}{}'(\lambda)+\chi^{(0)}{}''(\lambda)-5\Big[\big(\chi^{(0)}(\lambda)\big)^2+\chi^{(0)}{}'(\lambda)\Big]
 +\frac{25}{3}\chi^{(0)}(\lambda)\nonumber
 \\
 &\qquad-22\zeta_3\Big\}
 -\frac{32T_F^2n_f^2}{3C_A}
       \Big[\mathcal R{}'(\lambda)-\frac{10}{3}\mathcal R(\lambda)\Big] 
+\mathcal{O}(n_f)\,. 
 \label{eq:omega2-finite}
\end{align}
\vspace{-12pt}
\end{widetext}
}

Comparing the eigenvalues in Eqs.~(\ref{eq:omega-LO}--\ref{eq:omega2-finite}) with the anomalous dimensions in Eqs.~(\ref{eq:ren:D0}--\ref{eq:ren:D2}), we find that they satisfy the relation
\begin{equation}\label{eq:critical}
 \Gamma_D(J_L)=-\omega_G(\eps_*-J_L/2,\eps_*),
\end{equation}
where $\eps_*=\beta(\alpha_s)/(2\alpha_s)$.
More explicitly, this yields
\begin{equation}\label{eq:mapping-expanded}
 \begin{aligned}
 \Gamma_D^{(0)}(J_L)
&=
-\omega_G^{(0)}(-J_L/2,0)\,,
\\
\Gamma_D^{(1)}(J_L)
&=
-\omega_G^{(1)}(-J_L/2,0)
+\beta_0\,\partial_*\omega_G^{(0)}(-J_L/2,0)\,,
\\
 \Gamma_D^{(2)}(J_L) 
 &=- \omega_G^{(2)}(-J_L/2,0)
        -\frac{4T_Fn_f}{3}\partial_*\omega_G^{(1)}(-J_L/2,0)\\
 & -\frac{8T_F^2n^2_f}{9}\partial_*^2\omega_G^{(0)} (-J_L/2,0)+\mathcal{O}(n_f)\,,
 \nonumber
 \end{aligned}
\end{equation}
where $\partial_*=\partial_{\eps_*}+\partial_\lambda$ acts on $\omega_G(\lambda,\eps_*)$.
Equation~\eqref{eq:critical} provides a nontrivial generalization of the one-loop connection found in Ref.~\cite{Chang:2025zib} to the complete two-loop coefficient and the three-loop $n_f^2$ contribution at generic $J_L$.

\section{Implications}

The critical-dimension relation in Eq.~\eqref{eq:critical} implies that the BFKL detector and small-$x$ evolution probe the same Regge trajectory in two different conformal frames.

To see this explicitly, we introduce the special conformal transformation along the light-cone direction~\cite{Hofman:2008ar,Caron-Huot:2015bja,Vladimirov:2016dll,Vladimirov:2017ksc,Brunello:2025rhh},
\begin{equation}\label{eq:def:gc-map}
\mathbf{C}: \quad
  y^+ \rightarrow -\frac{1}{x^+},
  \quad
  y^- \rightarrow x^- - \frac{\vec{x}_\perp^2}{x^+},
  \quad
  \vec{y}_\perp \rightarrow \frac{\vec{x}_\perp}{x^+},
\end{equation}
which maps the shockwave plane $x^+ = 0$ to future null infinity ($y^+ \to \infty$).
Under $\mathbf{C}$, the BFKL detector in Eq.~\eqref{eq:DBFKL} at $z^\mu = (0,1,\vec{0}_\perp)$ can be related in the weak-coupling limit to the transverse-projected dipole operator~\cite{Balitsky:1995ub,Caron-Huot:2015bja},
\begin{equation}\label{eq:def:gc-map:born}
  \cD_{J_L}(z)\Big|_{\alpha_s\to 0} \;\propto\; \mathbf{C}\,\mathcal{U}_{J_L/2}\,\mathbf{C}^{-1}\Big|_{\alpha_s\to 0}.
\end{equation}
The expectation value of $\mathcal{U}_{J_L/2}$ in a forward collinear state yields the Fourier--Mellin projection of the forward BFKL Green's function $f(Y;\vec{q}_\perp,\vec{p}_\perp)$ onto the Mellin exponent $\lambda = \eps_* - J_L/2$.

To propagate Eq.~\eqref{eq:def:gc-map:born} to higher orders, we assume that both $\cD_{J_L}(z)$ and $\mathcal{U}_{J_L/2}$ can be renormalized appropriately at $d = 4 - 2\eps_*$ so that their commutators with $\mathbf{B}$ and $\mathbf{D}$ satisfy
\begin{equation}\label{eq:BD-comms}
\begin{aligned}
  {}[\mathbf{B},\,\cD_{J_L}^R(z)] &= -J_L\,\cD_{J_L}^R(z), \\
  [\mathbf{D},\,\cD_{J_L}^R(z)] &= -\Gamma_D(J_L)\,\cD_{J_L}^R(z), \\
  [\mathbf{B},\,\mathcal{U}_{J_L/2}^R] &= -\omega_G\!\left(\eps_* - \frac{J_L}{2},\,\eps_*\right)\mathcal{U}_{J_L/2}^R, \\
  [\mathbf{D},\,\mathcal{U}_{J_L/2}^R] &= J_L\,\mathcal{U}_{J_L/2}^R\,.
\end{aligned}
\end{equation}
Here $\mathbf{B}$ and $\mathbf{D}$ denote the longitudinal boost and dilatation generators, respectively.
In generic $d = 4 - 2\eps$ dimensional QCD, the trace anomaly breaks $\mathbf{D}$, whereas at $\eps = \eps_*$ both $\mathbf{B}$ and $\mathbf{D}$ are conserved~\cite{Braun:2013tva,Braun:2018mxm}.
Under the conformal transformation $\mathbf{C}$, they are exchanged up to a minus sign:
\begin{equation}\label{eq:CB-CD}
  \mathbf{C}\,\mathbf{B}\,\mathbf{C}^{-1} = -\mathbf{D},
  \qquad
  \mathbf{C}\,\mathbf{D}\,\mathbf{C}^{-1} = -\mathbf{B}.
\end{equation}

Viewing the commutators in Eq.~\eqref{eq:BD-comms} as eigenvalue equations, Eq.~\eqref{eq:CB-CD} shows that $\mathbf{C}\,\mathcal{U}_{J_L/2}^R\,\mathbf{C}^{-1}$ carries the same boost eigenvalue ($-J_L$) as $\cD_{J_L}^R(z)$.
Assuming that higher-order perturbative corrections to Eq.~\eqref{eq:def:gc-map:born} admit a regular expansion in a common eigenbasis of $\mathbf{B}$ and $\mathbf{D}$ at generic $J_L$, preserving the nonzero weak-coupling overlap between $\mathbf{C}\,\mathcal{U}_{J_L/2}^R\,\mathbf{C}^{-1}$ and $\cD_{J_L}^R(z)$ requires them  to be either proportional or degenerate, namely, 
\begin{equation}
  -\Gamma_D(J_L)\Big|_{d=4-2\eps_*} = \omega_G\!\left(\eps_* - \frac{J_L}{2},\,\eps_*\right). 
\end{equation} 

The critical-dimension relation in Eq.~\eqref{eq:critical} is not an isolated instance. Analogous critical-dimension mechanisms~\cite{Braun:2013tva,Braun:2018mxm} also underlie the conformal structure of the BK equation at the QCD Wilson--Fisher point~\cite{Balitsky:2024xvi}, the beta-function-dependent difference between non-global and Balitsky--JIMWLK evolution~\cite{Caron-Huot:2015bja}, the correspondence between  rapidity and soft anomalous dimensions~\cite{Vladimirov:2016dll,Vladimirov:2017ksc}, and detector--Regge relations in critical scalar theories~\cite{Caron-Huot:2022eqs,Li:2025knf}.

\section{Summary}
 
 We have computed the complete two-loop anomalous dimension of the BFKL detector in QCD together with its three-loop $n_f^2$ contribution from final-state color correlations in $\gamma^*\to X$.
Independently, we have extracted the BFKL eigenvalue from rapidity evolution in SCET, including the lower-loop $\eps$ dependence required for the comparison.
These results verify the critical-dimension relation
\[
 \Gamma_D(J_L)=-\omega_G\!\left(\eps_*-J_L/2,\eps_*\right)
\]
through two loops and at three loops in the large-$n_f$ approximation, where $\eps_*$ is fixed by the vanishing of the beta function in $d=4-2\eps_*$ dimensions.
This agreement supports the interpretation of final-state color correlations and small-$x$ evolution as different descriptions of the same Regge trajectory at the critical point.
Should this relation persist to higher orders, it offers a direct route to access higher-order spacelike small-$x$ dynamics from the timelike light-ray framework.

\section{Acknowledgments}
\begin{acknowledgments}
H. Chen is supported by the U.S. Department of Energy, Office of Science, Office of Nuclear Physics under grant Contract Number DE-SC0011090. T.-Z. Yang is supported by the National Natural Science Foundation of China under Grant No. 12647103. Z.-H. Zhang and H. X. Zhu are supported by the National Natural
Science Foundation of China under Grant No. 12425505.
Z.-H. Zhang is also supported by the Postdoctoral Fellowship Program of China Postdoctoral Science Foundation under Grant No. 2025M773427. H. X. Zhu
would like to thank the Erwin Schr\"odinger International
Institute for Mathematics and Physics (ESI) for hospitality during the program ``New Paradigms for Harnessing Quantum Field Theory at Colliders'', where part of this work was completed.
\end{acknowledgments}

\bibliographystyle{h-physrev-links}
\bibliography{BFKLnlo_v8}
 
\end{document}